\documentclass[11pt,a4paper]{article}

\usepackage[T1]{fontenc}
\usepackage[utf8]{inputenc}
\usepackage[a4paper,left=3cm,right=3cm,top=3cm,bottom=3cm]{geometry}
\usepackage{graphicx}
\usepackage{amsmath,amssymb,amsfonts}
\usepackage{booktabs}
\usepackage{xcolor}
\usepackage{tikz}
\usepackage{helvet}      
\usetikzlibrary{positioning}
\usepackage[super,sort&compress]{natbib}
\usepackage[font=small,labelfont=bf,labelsep=space,justification=justified,singlelinecheck=false]{caption}
\usepackage{titlesec}
\usepackage{lineno}
\usepackage[colorlinks=true,linkcolor=blue,citecolor=blue,urlcolor=blue]{hyperref}

\setcitestyle{citesep={,}}
\titleformat{\section}{\normalfont\Large\bfseries}{}{0pt}{}
\titleformat{\subsection}{\normalfont\large\bfseries}{}{0pt}{}
\titlespacing*{\section}{0pt}{2.4ex plus 0.5ex minus 0.2ex}{1.4ex plus 0.2ex}
\titlespacing*{\subsection}{0pt}{2.0ex plus 0.5ex minus 0.2ex}{1.0ex plus 0.2ex}

\begin{document}

\begin{center}
{\LARGE\bfseries Magnetic order in quasi-1D materials from interchain frustration\par}
\vspace{1.4em}
{\large Daan Vrancken$^{1,2}$, Simon Ganne$^{1}$, Jutho Haegeman$^{2*}$ and Veronique Van Speybroeck$^{1*}$\par}
\vspace{1.0em}
{\small
$^{1}$Center for Molecular Modeling, Ghent University, Technologiepark 46, 9052 Zwijnaarde, Belgium.\\
$^{2}$Department of Physics and Astronomy, Ghent University, Krijgslaan 281, 9000 Ghent, Belgium.\\[0.8em]
$^{*}$Corresponding author(s). E-mail(s): \href{mailto:Jutho.Haegeman@UGent.be}{Jutho.Haegeman@UGent.be};\\
\href{mailto:Veronique.VanSpeybroeck@UGent.be}{Veronique.VanSpeybroeck@UGent.be};\par}
\end{center}
\vspace{1.0em}

\begin{center}\textbf{Abstract}\end{center}
\vspace{-0.5em}
\begin{quote}
Long-range magnetic order in quasi-one-dimensional materials cannot arise from intrachain physics alone, as the Hohenberg--Mermin--Wagner theorem forbids spontaneous continuous-symmetry breaking in one-dimensional systems. We present an extended chain mean-field theory that treats interchain couplings at the mean-field level while solving the intrachain Hamiltonian with matrix product states to controlled accuracy. Unlike conventional chain Weiss theory, our approach couples sites at different positions along neighboring chains, introducing frustration and a richer phase diagram. For the one-dimensional Hubbard model, we find three magnetic phases: antiferromagnetic chains stacked in parallel or antiparallel, and ferromagnetic chains stacked antiparallel. Combining this framework with constrained random phase approximation downfolding, we construct an effective Hubbard model for Li$_2$CuO$_2$ from first principles. The self-consistent ground state, ferromagnetic chains coupled antiferromagnetically with maximal spin, agrees with the observed magnetic ordering and moment. This provides a practical route to predicting magnetic order in quasi-one-dimensional materials, extendable to quasi-two-dimensional materials.
\end{quote}
\bigskip

\section{Introduction}
The accurate description of strongly correlated materials remains one of the central challenges in condensed matter physics. Reliable simulation methods are essential for understanding these systems, as strong electron correlations give rise to a wide range of remarkable phenomena, including high-$T_c$ superconductivity \cite{bednorzPossibleHighTcSuperconductivity1986a, mattheissElectronicBandProperties1987, liSuperconductivityInfinitelayerNickelate2019, liSuperconductingDome$mathrmNd_1ensuremathxmathrmSr_xmathrmNiO_2$2020}, Mott insulating behavior \cite{hubbardElectronCorrelationsNarrow1963a, mottMetalInsulatorTransition1968a}, and spin liquid phases \cite{balentsSpinLiquidsFrustrated2010, savaryQuantumSpinLiquids2016, clarkQuantumSpinLiquids2021}. While approaches such as density functional theory (DFT) \cite{hohenbergInhomogeneousElectronGas1964a, kohnSelfConsistentEquationsIncluding1965a} and the $GW$ approximation \cite{hedinNewMethodCalculating1965a} have proven successful for many materials \cite{hafnerComputationalMaterialsDesign2006, neugebauerDensityFunctionalTheory2013, hybertsenFirstPrinciplesTheoryQuasiparticles1985}, they often fail to capture the essential physics of strong correlations \cite{morosanStronglyCorrelatedMaterials2012b, kentPredictiveTheoryCorrelated2018b, aryasetiawanElectronicStructureNiO1995, jiangElectronicPropertiesLanthanide2012}.

More accurate wavefunction-based methods, such as coupled-cluster theory \cite{bartlettCoupledclusterTheoryQuantum2007a, shavittManyBodyMethodsChemistry2009a} or full configuration interaction \cite{knowlesNewDeterminantbasedFull1984}, are computationally demanding and generally infeasible for solids. An alternative strategy is to employ downfolding techniques to derive effective low-energy models, such as the Hubbard model \cite{hubbardElectronCorrelationsNarrow1963a}, which retain the relevant degrees of freedom \cite{aryasetiawanDownfoldingMethodsManyElectron2022}. These effective models can then be treated using advanced many-body techniques. Quantum Monte Carlo (QMC) is a powerful approach in this context, but its applicability is limited by the sign problem \cite{zhangQuantumMonteCarlo2003, Gubernatis_Kawashima_Werner_2016}. Methods such as dynamical mean-field theory (DMFT), density matrix embedding theory (DMET), and their extensions map the lattice problem onto an impurity model that can be solved with high accuracy \cite{georgesDynamicalMeanfieldTheory1996a, kotliarElectronicStructureCalculations2006, kniziaDensityMatrixEmbedding2012}. However, their computational cost grows rapidly with cluster size, motivating ongoing efforts to overcome these limitations \cite{nusspickelSystematicImprovabilityQuantum2022}.

In recent work, we proposed tensor-network methods as a powerful framework for solving effective multi-band Hubbard models derived from real materials \cite{vranckenQuantitativeDescriptionStrongly2025b}. In particular, tensor networks provide an accurate description of ground states and low-lying excitations in low-dimensional systems \cite{ciracMatrixProductStates2021a}. One-dimensional systems can be treated efficiently using matrix product states (MPS) and the density matrix renormalization group (DMRG) \cite{whiteDensityMatrixFormulation1992a, schollwockDensitymatrixRenormalizationGroup2011a}, while projected entangled-pair states (PEPS) offer a promising Ansatz for two-dimensional systems \cite{verstraeteRenormalizationAlgorithmsQuantumMany2004a, verstraeteValencebondStatesQuantum2004}. Although most materials are intrinsically three-dimensional, many can be effectively described as weakly coupled layers (quasi-two-dimensional) or chains (quasi-one-dimensional, quasi-1D). For the quasi-1D systems we studied, our approach yielded band gaps in good agreement with both other theoretical methods and experimental results. Despite this success, magnetic properties could not be captured: the Hohenberg--Mermin--Wagner theorem \cite{hohenbergExistenceLongRangeOrder1967, merminAbsenceFerromagnetismAntiferromagnetism1966}, and its zero-temperature extension \cite{tanakaAbsenceSpontaneousSymmetry2004}, prohibit long-range magnetic order in purely one-dimensional quantum systems.

A natural way to overcome this limitation is to incorporate interchain coupling at the mean-field level, thereby enabling the emergence of long-range magnetic order. This approach, known as chain mean-field theory (CMFT), treats interchain interactions as an effective field acting on each chain, while intrachain interactions are handled more accurately. In its conventional formulation, often referred to as chain Weiss theory \cite{weissLhypotheseChampMoleculaire1907}, only interactions between sites at the same height in neighboring chains are included. More sophisticated formulations include neighboring chains explicitly, but at an increased computational cost \cite{sandvikMultichainMeanFieldTheory1999, todoImprovedChainMeanfield2008}. In a recent study, we combined CMFT with downfolding and matrix product states for several quasi-1D cuprates, which stabilizes the experimentally observed staggered magnetization that the purely one-dimensional treatment fails to capture \cite{staelensCombiningMatrixProduct2026}. However, in the repulsive Hubbard model, the equal-height restriction prevents the description of ferromagnetic (FM) chains and frustration arising from non-equal-height interchain interactions.

Building on this work, we investigate an extended CMFT framework to describe the magnetic properties of quasi-1D materials. Interchain couplings are treated at the mean-field level, while intrachain interactions are solved using MPS. By allowing interactions between sites at different positions along neighboring chains, we incorporate frustration effects and obtain a richer phase diagram. We first present the extended CMFT methodology and then apply it to the Hubbard model with interchain frustration, demonstrating its ability to capture the emergence of long-range magnetic order. In particular, the phase diagram as a function of the interchain coupling strengths is presented and the method is used to describe the magnetic configuration of the material Li$_2$CuO$_2$. Finally, we summarize our findings in the Discussion.

\section{Results}
\subsection{Extended chain mean-field theory}
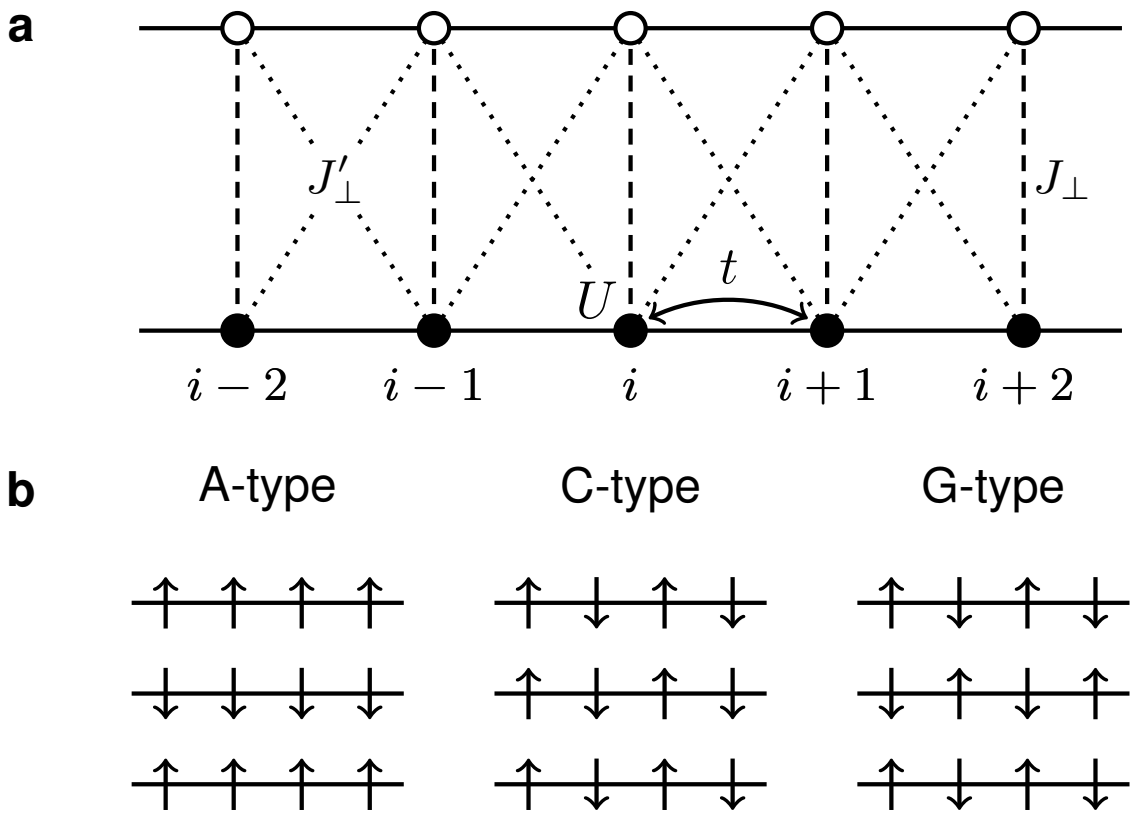
\begin{figure}[h]
	\centering
	\begin{tikzpicture}[thick, every node/.style={font=\fontsize{9}{9.6}\selectfont\sffamily}]
		\def\dx{1.3}   
		\def\H{2.0}    
		\foreach \y in {0,\H} {
			\draw[black] ({-0.5*\dx},\y) -- (0,\y);
			\draw[black] ({4*\dx},\y) -- ({4.5*\dx},\y);
		}
		\foreach \i in {0,...,3} {
			\draw[black] ({\dx*\i},0) -- ({\dx*(\i+1)},0);
			\draw[black] ({\dx*\i},\H) -- ({\dx*(\i+1)},\H);
			\draw[black, dotted] ({\dx*\i},0) -- ({\dx*(\i+1)},\H);
			\draw[black, dotted] ({\dx*(\i+1)},0) -- ({\dx*\i},\H);
		}
		\foreach \i/\lab in {0/i-2, 1/i-1, 2/i, 3/i+1, 4/i+2} {
			\draw[black, densely dashed] ({\dx*\i},0) -- ({\dx*\i},\H);
			\node[below=3pt] at ({\dx*\i},0) {$\lab$};
		}
		\node[inner sep=1pt] at ({\dx*4.2},{0.5*\H}) {$J_\perp$};
		\node[fill=white, inner sep=1pt] at ({\dx*0.5},{0.5*\H}) {$J'_\perp$};
		\draw[<->] ({2.5*\dx-0.53},0.08) arc (116:64:1.2);
		\node[inner sep=1pt, font=\fontsize{10}{10.5}\selectfont] at ({\dx*2.5},0.42) {$t$};
		\node[fill=white, font=\fontsize{10}{10.5}\selectfont, inner sep=1pt, above left=1pt and 1pt] at ({\dx*2},0) {$U$};
		\foreach \i/\lab in {0/i-2, 1/i-1, 2/i, 3/i+1, 4/i+2} {
			\filldraw[black] ({\dx*\i},0) circle (0.1);
			\filldraw[white, draw=black] ({\dx*\i},\H) circle (0.1);
			\node[below=3pt] at ({\dx*\i},0) {$\lab$};
		}
	
		\node[] at ({-1.1*\dx},\H) {\textbf{a}};

		\def\sx{0.45}    
		\def\sy{0.6}     
		\def\ah{0.17}    
		\def\yb{-1.8}    
		\def\pg{2.4}     
		\foreach \p/\name in {0/A-type, 1/C-type, 2/G-type} {
			\pgfmathsetmacro{\xc}{2*\dx + \pg*(\p-1)}   
			\node[] at (\xc,{\yb+0.75}) {\name};
			\foreach \r in {0,1,2} {
				\pgfmathsetmacro{\y}{\yb-\sy*\r}
				\draw[black] ({\xc-2*\sx},\y) -- ({\xc+2*\sx},\y);
				\foreach \c in {0,...,3} {
					\ifcase\p
						\pgfmathtruncatemacro{\spin}{mod(\r,2)}
					\or
						\pgfmathtruncatemacro{\spin}{mod(\c,2)}
					\or
						\pgfmathtruncatemacro{\spin}{mod(\r+\c,2)}
					\fi
					\pgfmathsetmacro{\x}{\xc+\sx*(\c-1.5)}
					\pgfmathsetmacro{\d}{1-2*\spin}
					\draw[->] (\x,{\y-\d*\ah}) -- (\x,{\y+\d*\ah});
				}
			}
		}
		\node[] at ({-1.1*\dx}, {\yb+0.75}) {\textbf{b}};
	\end{tikzpicture}
	\caption{\textbf{Interchain couplings and magnetic orders of coupled chains.} \textbf{a} Schematic representation of two neighboring chains with intrachain nearest-neighbor hopping $t$ (solid arrow) and on-site interaction $U$. They are coupled by vertical exchange $J_\perp$ (dashed lines) and diagonal exchange $J'_\perp$ (dotted lines) interactions. \textbf{b} Spin configurations illustrating A-, C-, and G-type antiferromagnetic order in quasi-1D systems.}
	\label{fig:magnetic-orders}
\end{figure}

Downfolding techniques, such as the constrained random phase approximation (cRPA) \cite{aryasetiawanFrequencydependentLocalInteractions2004a, aryasetiawanCalculationsHubbard$U$2006b}, use an initial DFT calculation to construct an effective Hamiltonian for the low-energy subspace of a strongly correlated material. This yields hopping and screened interaction parameters between the selected target bands, which define a Hubbard model describing the low-energy physics of the system. In this work, we focus on the single-band Hubbard model for simplicity, but our approach extends readily to multiple bands and longer-range hopping and interactions. The Hamiltonian of the simple Hubbard model is defined as
\begin{equation}
	H_{0} = -t \sum_{\langle i,j \rangle, \sigma} (c_{i\sigma}^\dagger c_{j\sigma} + \text{h.c.}) + U \sum_i n_{i\uparrow} n_{i\downarrow},
\end{equation}
where $t$ is the hopping amplitude, $U$ is the on-site Coulomb repulsion, $c_{i\sigma}^\dagger$ ($c_{i\sigma}$) creates (annihilates) an electron with spin $\sigma$ at site $i$, and $n_{i\sigma} = c_{i\sigma}^\dagger c_{i\sigma}$ is the number operator. The intrachain terms are depicted in Fig.~\ref{fig:magnetic-orders}a.

For quasi-one- or quasi-two-dimensional materials, interchain or interlayer hopping and interaction parameters can also be derived via the downfolding procedure. Let $t_\perp$ denote the hopping amplitude between site $i$ in one chain/layer and the same site $i$ in another, and $V_\perp$ the corresponding interchain interaction. At half filling and in the strong-coupling limit ($U-V_\perp \gg t_\perp$), the interchain Hubbard model maps onto an effective Heisenberg model with exchange coupling $J_\perp = 4t_\perp^2/(U - V_\perp)$ \cite{staelensCombiningMatrixProduct2026}. The direct Hund's exchange coupling derived from cRPA can likewise be included. Away from half filling, an additional interchain hopping term survives, leading to an interchain $t$-$J$ model rather than a pure Heisenberg model. This term can be treated separately using the self-consistent mean-field theory of Bollmark \textit{et al.} \cite{bollmarkSolving2D3D2023}. For simplicity, we restrict our attention to the half-filled case, where this hopping term vanishes after the corresponding perturbation theory is carried out. Under these considerations, the interchain Hamiltonian reads
\begin{equation}
	H_{\perp} =  J_\perp \sum_{\alpha=1}^N \sum_{i} \mathbf{S}_{i,0} \cdot \mathbf{S}_{i,\alpha},
\end{equation}
with $\mathbf{S}_{i,\alpha} = (S_{i,\alpha}^x, S_{i,\alpha}^y, S_{i,\alpha}^z)$ the spin-1/2 operator at site $i$ in chain $\alpha$. The index $\alpha=0$ corresponds to the reference chain, and $\alpha=1,\dots,N$ to the neighboring chains.

By treating the interchain coupling at the mean-field level, spin fluctuations between neighboring chains are neglected, and the interchain term can be approximated by an effective field
\begin{equation}
	\mathbf{S}_{i,0} \cdot \mathbf{S}_{i,\alpha} \approx \mathbf{S}_{i,0} \cdot \langle \mathbf{S}_{i,\alpha} \rangle + \langle \mathbf{S}_{i,0} \rangle \cdot \mathbf{S}_{i,\alpha} - \langle \mathbf{S}_{i,0} \rangle \cdot \langle \mathbf{S}_{i,\alpha} \rangle.
\end{equation}
This approximation allows the chains to be decoupled, such that the Hamiltonian for a single reference chain can be written as
\begin{equation}
	H = H_{0} + N J_\perp \sum_i \left(\mathbf{S}_{i,0} \cdot \langle \mathbf{S}_{i,1} \rangle - \frac{1}{2}\langle \mathbf{S}_{i,0} \rangle \cdot \langle \mathbf{S}_{i,1} \rangle \right). \label{eq:h_tot0}
\end{equation}
After computing the ground state of this system, we can determine the local spin expectation values $\langle\mathbf{S}_{i,0}\rangle$. Inserting these results back into the Hamiltonian as the updated mean field $\langle\mathbf{S}_{i,1}\rangle$ and repeating this procedure until convergence yields a self-consistent solution. Because the Hamiltonian is invariant under global spin rotations, only the relative spin orientation between neighboring chains is physically meaningful. To make the input and output fields directly comparable, we gauge-fix the spin configuration by a global rotation after every iteration. This allows us to introduce the angle $\theta$ between the input mean field $\langle\mathbf{S}_{i,1}\rangle$ and the output $\langle\mathbf{S}_{i,0}\rangle$ as an order parameter for the interchain order: $\theta \approx 0$, $\theta \approx \pi$, and intermediate angles correspond to FM, AFM, and spiral interchain order, respectively. The gauge fixing procedure is described in detail in the Methods section.

Since $4t_\perp^2/(U - V_\perp)$ will generally be positive, restricting the interaction to identical heights within the chains (dashed lines in Fig.~\ref{fig:magnetic-orders}a) invariably favors antiferromagnetic (AFM) chains stacked antiparallel. To explore more general magnetic configurations, we extend the mean-field approximation to include interactions between sites at different vertical positions in neighboring chains. This extension introduces frustration effects, which may significantly enrich the phase diagram and allow for the emergence of non-trivial magnetic orders. For instance, let us include a coupling between site $i$ in the reference chain and sites $i \pm 1$ in the neighboring chains (dotted lines in Fig.~\ref{fig:magnetic-orders}a). The Hamiltonian is then given by
\begin{equation}
H = H_0 + \sum_i \mathbf{h}_i \cdot \mathbf{S}_{i,0} -\frac{1}{2} \sum_i \mathbf{h}_i \cdot \langle \mathbf{S}_{i,0} \rangle, \label{eq:h_tot}
\end{equation}
where the effective field $\mathbf{h}_i$ is defined as
\begin{equation}
\mathbf{h}_i = J_\perp \langle \mathbf{S}_{i,1} \rangle + J_{\perp}'\left(\langle \mathbf{S}_{i-1,1} \rangle + \langle \mathbf{S}_{i+1,1} \rangle \right).
\end{equation}
While the final term in Eq.~(\ref{eq:h_tot}) is a constant double-counting correction which can be omitted during the self-consistency cycle, it must be taken into account when comparing the energies of different self-consistent solutions. This is particularly important when several solutions exist and the global minimum has to be identified. Furthermore, although we have set the coordination number $N=1$ for simplicity, the general case is easily restored via the transformations $J_\perp \rightarrow N J_\perp$ and $J_{\perp}' \rightarrow N J_{\perp}'$. In the following, we apply this extended CMFT framework to the one-dimensional Hubbard model, mapping its phase diagram as a function of the interchain coupling parameters $J_\perp$ and $J_{\perp}'$, and use it to study the material Li$_2$CuO$_2$.

\subsection{Phase diagram}
\begin{figure}[h]
	\centering
	\includegraphics[width=\textwidth]{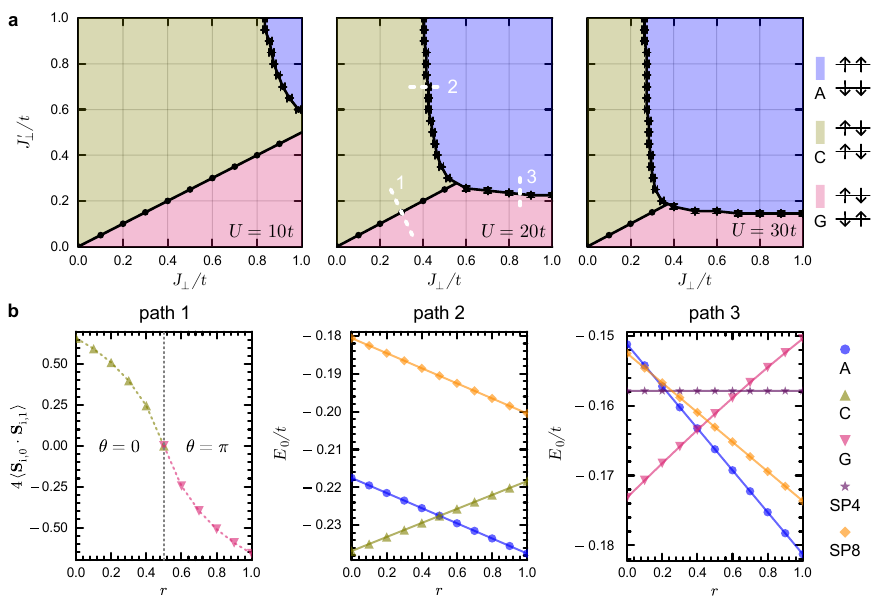}
	\caption{\textbf{Magnetic phase diagram of the one-dimensional Hubbard model with interchain frustration.} \textbf{a} Phase diagram of the one-dimensional Hubbard model as a function of the interchain coupling parameters $J_\perp$ and $J_\perp'$ for $U/t = 10, 20, 30$. Three phases are identified: A-type antiferromagnet with antiparallel FM chains (blue), C-type antiferromagnet with parallel AFM chains (green), and G-type antiferromagnet with antiparallel AFM chains (pink). \textbf{b} System evolution for $U = 20t$ along three paths that cross phase boundaries (marked in the phase diagram). Each path is parameterized as $(J_\perp/t, J_\perp'/t) = (1-r)\mathbf{A} + r\mathbf{B}$ for $r \in [0,1]$, with the following endpoints: Path 1: $\mathbf{A} = (0.25, 0.25)$, $\mathbf{B} = (0.35, 0.05)$; Path 2: $\mathbf{A} = (0.34, 0.7)$, $\mathbf{B} = (0.5, 0.7)$; Path 3: $\mathbf{A} = (0.85, 0.18)$, $\mathbf{B} = (0.85, 0.30)$. For path 1, the inner product of spins between neighboring chains is plotted. They are either parallel ($\theta=0$) or antiparallel ($\theta=\pi$). For paths 2 and 3, the ground state energy per site $E_0$ is shown for different self-consistent solutions: AFM chains (C/G-type), FM chains (A-type), and coplanar spin spirals (SP) with periods 4 and 8.}
	\label{fig:phasediagram}
\end{figure}

We apply the extended CMFT framework to the one-dimensional Hubbard model at half filling and determine its phase diagram. The single-chain Hamiltonian, as defined in Eq.\ \eqref{eq:h_tot}, is solved using MPS and DMRG in the thermodynamic limit, while the field $\mathbf{h}_i$ is computed self-consistently. The resulting phase diagrams are shown in Fig.~\ref{fig:phasediagram}a for $U/t = 10, 20, 30$. At $J_\perp = J_\perp' = 0$, we recover the non-magnetic ground state of the isolated chain, as expected. This non-magnetic phase persists along the diagonal $J_\perp = 2J_\perp'$, up to some critical coupling strength. Along this line, the two interchain interactions contribute equally, since each unit cell contains two $J_\perp'$ bonds but only one $J_\perp$ bond.

To the right of the diagonal, where $J_\perp$ is dominant, the system orders antiferromagnetically within each chain, with chains aligned antiparallel to their neighbors, corresponding to G-type AFM order. Above the diagonal, where $J_\perp'$ is dominant, the intrachain order is again AFM, but chains are now aligned parallel to their neighbors, corresponding to C-type AFM order. When both $J_\perp$ and $J_\perp'$ are sufficiently large, FM chains are formed. These chains align antiparallel to each other, placing the system in an A-type AFM phase. In this region, the spins are exactly at their maximal value, independent of the precise values of $J_\perp$ and $J_\perp'$. The larger the value of $U/t$, the earlier this regime is reached. This can be understood intuitively from the Hubbard-to-Heisenberg mapping, in which the intrachain exchange is $J = 4t^2/U$ for $U \gg t$, so that $J/t$ decreases with increasing $U/t$. The AFM intrachain coupling then becomes weaker relative to $J_\perp$ and $J_\perp'$, which cannot be satisfied simultaneously by AFM chains. The frustration is therefore resolved by FM chains. Fig.~\ref{fig:magnetic-orders}b gives a schematic representation of the different AFM phases.

Interestingly, the global structure of the phase diagram shows some similarities with that of the spin-1/2 Heisenberg model on the Shastry--Sutherland lattice (SSL) -- which also exhibits spin frustration -- with a combination of AFM and FM interactions \cite{sriramshastryExactGroundState1981, furukawaFerromagneticallyCoupledDimers2011, chatterjeeQuantumPhaseDiagram2026}. For example, the diagonal exhibits a perfect spinless dimer state, while the upper-right corner corresponds to an FM state (the equivalent here being the FM order within chains). The $(0,\pi)$ and $(\pi,0)$ stripes on the SSL correspond to the C- and G-type AFM phases, respectively. Although this similarity is noteworthy, it serves as a qualitative observation, given that the present work features different interactions, lattice geometry, and AFM couplings exclusively.

Fig.~\ref{fig:phasediagram}b illustrates the system behavior along three distinct paths that cross the different phase boundaries for $U = 20t$. For path 1, which traverses the diagonal boundary, we plot the inner product of spins between neighboring chains. The system exhibits parallel interchain order ($\theta=0$) for $r \in [0, 0.5)$ and antiparallel order ($\theta=\pi$) for $r \in (0.5, 1.0]$. Crucially, the staggered magnetization does not jump discontinuously at the boundary but instead decreases gradually, becomes zero at the critical point, and then gradually increases again. This smooth, continuous variation of the order parameter through the phase transition is characteristic of a second-order transition.

For paths 2 and 3, the ground state energy per site $E_0$ is shown for several self-consistent solutions: AFM chains (C/G-type), FM chains (A-type), and coplanar spin spirals (SP) with periods 4 and 8. Path 2 exhibits a transition from C-type to A-type order, while path 3 shows a transition from G-type to A-type. The sudden jumps from C-/G-type to A-type are indicative of first-order transitions. The spiral states emerge as metastable solutions, with FM chains representing the limiting case of a spiral with infinite period and AFM the limiting case of period 2. Notably, these spiral states never become the ground state as their energy consistently exceeds that of one or more collinear solutions.

\subsection{Application to a quasi-1D material}
\begin{figure}[h]
	\centering
	\includegraphics[width=\textwidth]{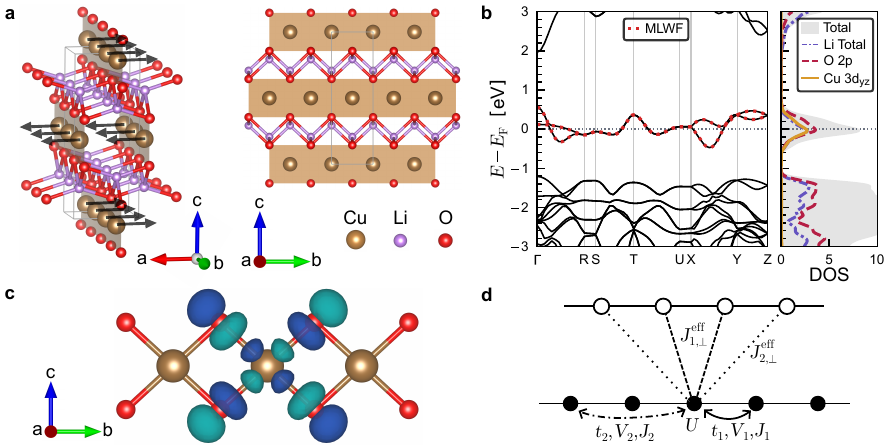}
	\caption{\textbf{Crystal structure, Wannier functions, and effective model of Li$_2$CuO$_2$.} \textbf{a} Crystal structure of Li$_2$CuO$_2$ in two views. The dark arrows represent the experimentally observed magnetic order. \textbf{b} DFT band structure of Li$_2$CuO$_2$, the two Wannier-interpolated bands (MLWF), and the density of states (DOS) projected onto the oxygen 2p, Cu 3d$_\textrm{yz}$, and lithium atomic orbitals. High-symmetry points in the Brillouin zone are given in the Methods section. \textbf{c} Wannier orbital defining the low-energy subspace. The colors (blue/teal) indicate the sign of the wavefunction. \textbf{d} Schematic representation of the interactions included in the effective model. $U$ is the on-site Coulomb interaction, while solid and dash-dotted arrows denote nearest- and next-nearest-neighbor intrachain hopping ($t_i$), Coulomb ($V_i$), and exchange ($J_i$). Dashed and dotted lines denote nearest- and next-nearest-neighbor effective interchain exchange interactions ($J_{i,\perp}^\text{eff}$).}
	\label{fig:li2cuO2}
\end{figure}

Li$_2$CuO$_2$ is a quasi-1D cuprate that has been studied extensively, both experimentally and theoretically \cite{sapinaCrystalMagneticStructure1990, mizunoInterchainInteractionsMagnetic1999,  degraafMagneticStructureLi_2CuO_22002,chungOxygenMomentFormation2003, xiangAbsenceSpiralMagnetic2007, kordatosDefectsLithiumMigration2018}. It consists of chains of edge-sharing CuO$_4$ plaquettes running along the $b$ direction (Fig.~\ref{fig:li2cuO2}a), with the Cu ions carrying spin-1/2 moments. Neutron scattering experiments show that Li$_2$CuO$_2$ orders magnetically at low temperature into FM planes that are stacked antiferromagnetically along the $c$ axis \cite{sapinaCrystalMagneticStructure1990, chungOxygenMomentFormation2003}. This configuration has been proposed to arise from interchain frustration \cite{mizunoInterchainInteractionsMagnetic1999, degraafMagneticStructureLi_2CuO_22002}, a hypothesis we test here using the extended CMFT framework. Earlier computational studies often rely on empirical input, such as fitted exchange or DFT+U parameters \cite{mizunoInterchainInteractionsMagnetic1999, xiangAbsenceSpiralMagnetic2007}. In contrast, our approach starts entirely from first principles.

Following the combined downfolding and tensor-network methodology developed in our previous work \cite{vranckenQuantitativeDescriptionStrongly2025b}, we derive an effective single-band Hubbard model at half filling for Li$_2$CuO$_2$. The starting point for the cRPA step is a spin-unpolarized DFT calculation, so that all spin dependence is generated dynamically by the effective model rather than inherited from the DFT step. Two maximally localized Wannier functions (MLWFs) \cite{marzariMaximallyLocalizedWannier2012} are constructed for the two bands crossing the Fermi level (Fig.~\ref{fig:li2cuO2}b), arising from the two Cu atoms in the conventional orthorhombic unit cell. These Wannier functions, shown in Fig.~\ref{fig:li2cuO2}c, are equivalent by symmetry, allowing a single-band model to be constructed. The partial density of states, obtained by projecting the bands onto atomic orbitals, reveals that this band arises from a hybridized state of the Cu 3d$_\textrm{yz}$ orbital with the surrounding oxygen 2p orbitals. cRPA is then used to compute the screened interaction parameters, while the hopping parameters are obtained as tight-binding matrix elements in the Wannier basis, corrected for double counting to remove the Hartree-level interactions already treated explicitly by the effective model. The full downfolding workflow is described in detail in Ref.~\citenum{vranckenQuantitativeDescriptionStrongly2025b}.

Because neighboring chains are shifted with respect to the reference chain, the interchain couplings are geometrically frustrated (Fig.~\ref{fig:li2cuO2}a), and we adopt an effective Hamiltonian of the form
\begin{align}
	H =& H_0 + H_\perp \\
	H_0 =& -t_1\!\!\sum_{\langle i,j\rangle, \sigma} (c_{i\sigma}^\dagger c_{j\sigma} + \text{h.c.}) - t_2\sum_{\langle\langle i,j\rangle\rangle, \sigma} (c_{i\sigma}^\dagger c_{j\sigma} + \text{h.c.}) \nonumber \\
	& + U \sum_i n_{i\uparrow} n_{i\downarrow} + V_1 \sum_{\langle i,j\rangle} n_i n_j + V_2 \sum_{\langle\langle i,j\rangle\rangle} n_i n_j \nonumber \\
	& + J_1 \sum_{\langle i,j\rangle,\sigma,\sigma'} (c_{i\sigma}^\dagger c_{j\sigma'}^\dagger c_{i\sigma'}c_{j\sigma} + c_{i\sigma}^\dagger c_{i\sigma'}^\dagger c_{j\sigma'}c_{j\sigma}) \nonumber \\
	& + J_2 \sum_{\langle\langle i,j\rangle\rangle,\sigma,\sigma'} (c_{i\sigma}^\dagger c_{j\sigma'}^\dagger c_{i\sigma'}c_{j\sigma} + c_{i\sigma}^\dagger c_{i\sigma'}^\dagger c_{j\sigma'}c_{j\sigma}) \\
	H_\perp =& \sum_i \mathbf{h}_i \cdot \mathbf{S}_{i,0} -\frac{1}{2} \sum_i \mathbf{h}_i \cdot \langle \mathbf{S}_{i,0} \rangle, \\
	\mathbf{h}_i =& \,4J_{1,\perp}^\text{eff} \left(\langle \mathbf{S}_{i,1}\rangle + \langle\mathbf{S}_{i+1,1}\rangle\right) \nonumber \\
	& + 4J_{2,\perp}^\text{eff} \left(\langle \mathbf{S}_{i-1,1}\rangle + \langle\mathbf{S}_{i+2,1}\rangle\right)
\end{align}
with $\langle\langle i,j\rangle\rangle$ denoting next-nearest-neighbor bonds along the chain and $\perp$ interchain quantities. Beyond the terms already studied in the previous subsection, $H_0$ now also includes the nearest- and next-nearest-neighbor direct Coulomb ($V_1$, $V_2$), exchange, and pair-hopping ($J_1$, $J_2$) interactions, since these may also influence the selected spin configuration. Fig.~\ref{fig:li2cuO2}d depicts the different interactions present in the model. The geometry reduces the interchain field $\mathbf{h}_i$ to two pairs of contributions: nearest-neighbor couplings to sites $i$ and $i{+}1$, and next-nearest-neighbor couplings to sites $i{-}1$ and $i{+}2$, each summed over the neighboring chains in the planes directly above and below the reference chain, giving a coordination number $N=4$. Couplings to chains within the same $ab$ plane are neglected, since the vacuum gap between them strongly suppresses the corresponding Wannier-function overlap and hence the associated interactions. The interchain coupling constants follow as
\begin{align}
	J_{1,\perp}^\text{eff} &= \frac{4t_{1,\perp}^2}{U-V_{1,\perp}} - J_{1,\perp} \\
	J_{2,\perp}^\text{eff} &= \frac{4t_{2,\perp}^2}{U-V_{2,\perp}} - J_{2,\perp}
\end{align}
where $J_{1,\perp}$ and $J_{2,\perp}$ are the direct exchange parameters obtained directly from cRPA for the respective bonds.

The calculated parameters are summarized in Table~\ref{tab:parameters}. Notably, the interchain coupling $J_{2,\perp}^\text{eff}$ is roughly four times larger in magnitude than $J_{1,\perp}^\text{eff}$ despite spanning a longer physical distance. This counterintuitive trend aligns with the findings of Xiang \textit{et al.}~\cite{xiangAbsenceSpiralMagnetic2007}, who attributed it to a more favorable orbital overlap along this exchange path. Furthermore, the two interactions carry opposite signs: $J_{1,\perp}^\text{eff}$ is FM, whereas $J_{2,\perp}^\text{eff}$ is AFM.

\begin{table}[h]
\caption{\textbf{Parameters for the effective Hubbard model of Li$_2$CuO$_2$.} All values in eV.}\label{tab:parameters}
\begin{tabular}{@{}lrlr@{}}
\toprule
\multicolumn{2}{@{}l}{Intrachain} & \multicolumn{2}{l}{Interchain} \\
\midrule
$t_1$ & $-0.09050$ & $t_{1,\perp}$ & $-0.01786$ \\
		$t_2$ & $-0.07910$ & $V_{1,\perp}$ & 0.67487 \\
		$U$ & 3.51209 & $J_{1,\perp}$ & 0.00077 \\
		$V_1$ & 1.44047 & $J_{1,\perp}^\text{eff}$ & $-0.00032$ \\
		$V_2$ & 0.78414 & $t_{2,\perp}$ & 0.04195 \\
		$J_1$ & 0.02779 & $V_{2,\perp}$ & 0.58009 \\
		$J_2$ & 0.00127 & $J_{2,\perp}$ & 0.00106 \\
		 &  & $J_{2,\perp}^\text{eff}$ & 0.00134 \\
\bottomrule
\end{tabular}
\end{table}

After running the self-consistent loop for the same variety of initial conditions as described in Methods, the ground state we obtain is an FM chain, coupled antiferromagnetically to its neighbors (A-type antiferromagnet). The spins are in the maximal-spin state, corresponding to a magnetic moment of 1~$\mu_B$ per Cu atom. Both the resulting magnetic order and moment agree with experiment, which finds approximately 0.96~$\mu_B$ \cite{sapinaCrystalMagneticStructure1990, chungOxygenMomentFormation2003}.

The FM order along each chain arises solely from intrachain physics: it remains the ground state even when the interchain coupling is switched off entirely, with the exchange terms $J_1$ and $J_2$ acting as the primary driving mechanism. The interchain coupling instead governs the relative alignment between chains, where the nearest- and next-nearest-neighbor channels compete in frustration-like fashion. Here, the AFM exchange $J_{2,\perp}^\text{eff}$ dominates over $J_{1,\perp}^\text{eff}$, fixing the coupling between neighboring chains. This ab initio prediction, obtained without any empirical input, thus supports the interchain-frustration hypothesis for Li$_2$CuO$_2$ and demonstrates the extended CMFT framework as a viable route to resolving magnetic order in quasi-1D materials from first principles.

\section{Discussion}
We have introduced an extended chain mean-field theory that treats interchain couplings at the mean-field level while solving the intrachain problem with matrix product states. Whereas our previous work used tensor-network methods to describe band gaps in quasi-1D materials \cite{vranckenQuantitativeDescriptionStrongly2025b} and combined them with CMFT to capture experimentally observed staggered magnetization \cite{staelensCombiningMatrixProduct2026}, the extended framework also resolves the order within individual chains and their relative alignment. Applied to the one-dimensional Hubbard model, it yields a rich phase diagram as a function of the two interchain coupling strengths, comprising C-type and G-type AFM phases and an A-type AFM phase of antiparallel FM chains, separated by both continuous and first-order transitions. The frustration introduced by this extension is essential: restricting the coupling to equal-height sites would preclude the emergence of phases other than the G-type.

Combining this framework with a first-principles downfolding workflow, we constructed an effective single-band Hubbard model for the quasi-1D cuprate Li$_2$CuO$_2$ directly from cRPA, with no empirical input. The resulting self-consistent ground state -- FM chains coupled antiferromagnetically to their neighbors, with spins in the maximal-spin state -- matches the experimentally observed magnetic structure and ordered moment. We find that this order is stabilized by a next-nearest-neighbor interchain coupling that is both larger in magnitude and AFM in sign, dominating over a more delicate nearest-neighbor term.

More broadly, this work demonstrates that combining ab initio downfolding with tensor-network solutions of the intrachain problem, extended through mean-field interchain coupling, provides a practical and material-specific route to predicting magnetic order in quasi-1D compounds. A natural extension is the application to quasi-two-dimensional materials, where the interlayer coupling could similarly be treated at the mean-field level while the intralayer physics is solved using projected entangled-pair states. Further avenues include incorporating longer-range or multi-band interactions derived directly from downfolding, and extending the framework beyond half filling, where the surviving interchain hopping must instead be treated at the mean-field level as well. 

\section{Methods}
\subsection{Chain mean-field theory}
The procedure is implemented in the Julia programming language, using the package HubbardTN.jl \cite{daanvranckenDaanVranckenHubbardTNjl2026}, which builds upon MPSKit.jl \cite{Devos_MPSKit_2026} and TensorKit.jl \cite{Devos_TensorKit_jl_A_Julia_2025}. The single-chain Hamiltonian is solved using infinite two-site DMRG in the thermodynamic limit, with a convergence threshold of $10^{-6}$ for the energy. The bond dimension is determined by keeping all singular values larger than $10^{-5}$ in the singular value decomposition. The self-consistent cycle is started from different initial guesses to ensure that the obtained solution is not a local minimum. In particular, we consider random initial fields, as well as fields corresponding to FM, AFM, coplanar spirals, and all classical collinear configurations with a period of up to 8 sites. The loop is considered converged when the maximum change in the local spins is less than $10^{-5}$. Pulay mixing is used to stabilize convergence.

After every iteration, the spin configuration is gauge-fixed by applying a global SO(3) rotation that aligns the reference site magnetization with the positive $z$-axis, followed by a rotation around $z$ that pins the first spin with a non-negligible in-plane component along the positive $x$-axis. This removes the global rotational degeneracy and makes configurations across iterations directly comparable. The gauge fixing also allows us to characterize the interchain magnetic order from the self-consistency cycle: the polar angle $\theta$ between input and output fields serves as an order parameter. Specifically, $\theta \approx 0$ corresponds to FM order, $\theta \approx \pi$ to AFM order, and intermediate values are indicative of spiral interchain order. 

Not every arrangement of chains is compatible with arbitrary relative angles. For instance, a triangular lattice of chains cannot accommodate AFM interchain order ($\theta = \pi$), whereas a square lattice can support arbitrary angles, since the neighboring chains of the reference chain do not mutually constrain each other. Imposing or relaxing constraints on the allowed angles thus provides a way to probe the phase diagram under different lattice geometries and levels of frustration. In the present work, we allow for arbitrary angles as we consider square lattices of chains.

\subsection{Construction of the effective model}
DFT calculations for Li$_2$CuO$_2$ were performed using the Python package GPAW \cite{mortensenGPAWOpenPython2024}, which is based on the projector-augmented wave method \cite{blochlProjectorAugmentedwaveMethod1994}, in conjunction with the Atomic Simulation Environment (ASE) \cite{hjorthlarsenAtomicSimulationEnvironment2017}.

Structural optimization was carried out using the Perdew--Burke--Ernzerhof (PBE) generalized gradient approximation (GGA) functional \cite{perdewGeneralizedGradientApproximation1996}. To account for van der Waals interactions, Grimme's DFT-D3 method \cite{grimmeSemiempiricalGGAtypeDensity2006, grimmeConsistentAccurateInitio2010} with Becke--Johnson damping \cite{grimmeEffectDampingFunction2011} was employed. We used a plane-wave cutoff energy of 800~eV and a $7 \times 9 \times 3$ Monkhorst--Pack $k$-point grid for Brillouin zone sampling. The structure was fully relaxed until the residual forces on all atoms were below 0.001~eV/Å. Spin-polarized DFT was utilized, with the initial magnetic moments configured to reflect the experimentally observed magnetic order of antiferromagnetically coupled FM planes \cite{sapinaCrystalMagneticStructure1990, chungOxygenMomentFormation2003}.

The ground-state DFT calculation underlying the cRPA downfolding was performed with GPAW using the PBE-GGA functional, a plane-wave cutoff energy of 1000~eV, and an $11 \times 13 \times 5$ Monkhorst--Pack $k$-point grid. Spin-unpolarized calculations were enforced so that the spin physics is described entirely by the low-energy effective model. The band structure was calculated along the path shown in Fig.~\ref{fig:li2cuO2}b, through the high-symmetry points $\Gamma = (0,0,0)$, $\textrm{R} = (0.5,0.5,0.5)$, $\textrm{S} = (0.5,0.5,0)$, $\textrm{T} = (0.5,0,0.5)$, $\textrm{U} = (0,0.5,0.5)$, $\textrm{X} = (0,0.5,0)$, $\textrm{Y} = (0.5,0,0)$, and $\textrm{Z} = (0,0,0.5)$, given in fractional reciprocal-lattice coordinates. The cRPA calculations were carried out with an in-house implementation that interfaces with GPAW and Wannier90~\cite{pizziWannier90CommunityCode2020}.

\section{Code availability}
Code used in this work is available on GitHub at \url{https://github.com/DaanVrancken/Supporting-Info}. The in-house cRPA implementation is available from the authors upon request.

\section{Data availability}
All relevant data produced in this work, such as the model parameters and the tensor-network results, are given in the paper. The input files are available in the GitHub repository \url{https://github.com/DaanVrancken/Supporting-Info}, and all other data can be reproduced with the scripts provided there.

\bibliographystyle{sn-nature}
\bibliography{paper_CMFT_npj}

\section{Acknowledgements}
This work is supported by the Research Board of Ghent University (BOF) through a Concerted Research Action (BOF23/GOA/021). V.~V.~S.~acknowledges the Research Board of Ghent University (BOF). J.~H.~and D.~V.~acknowledge the Fund for Scientific Research-Flanders (FWO) via grant no.~3G011920 and no.~11A3D26N, respectively. The computational resources and services used in this work were provided by the VSC (Flemish Supercomputer Center), funded by the FWO and the Flemish Government. The funders played no role in study design, data collection, analysis and interpretation of data, or the writing of this manuscript.

\section{Author contributions}
D.V.~performed all computations, analyzed the results and wrote the manuscript. S.G.~developed the in-house cRPA code. J.H.~and V.V.S.~supervised the work. All authors participated in discussions and approved the final manuscript.

\section{Competing interests}
The authors declare no competing interests.

\end{document}